\documentclass[%
 preprint,
 amsmath,amssymb,
 aps, physrev,
]{revtex4-2}

\usepackage{graphicx}%
\usepackage{hyperref}
\usepackage{xcolor}
\usepackage{setspace}

\begin{document}

\title{Spatial and Seasonal Variability in the Dispersal of Microplastics and Larger Plastic Debris in Lake Ontario}

\author{%
Leyun Feng\textsuperscript{1},\;
Jinkun Ni\textsuperscript{2},\;
and Sunghwan ``Sunny'' Jung\textsuperscript{1,*}\\[0.4em]
\normalsize\itshape
\textsuperscript{1}Department of Biological and Environmental Engineering,
Cornell University, Ithaca, NY 14853, USA\\
\normalsize\itshape
\textsuperscript{2}Department of Mathematics, University of Illinois
Urbana--Champaign, Champaign, IL 61820, USA\\[0.3em]
\normalfont\normalsize\textsuperscript{*}Corresponding author: sj737@cornell.edu}
\date{\small{\today}}

\begin{abstract}
The spatial distribution of microplastics and larger plastic debris in Lake Ontario depends on both release location and seasonal circulation patterns. By combining hydrodynamic analysis with Lagrangian particle tracking, we investigate particle dispersal over two seasonal cycles (December 2024--November 2026), weighting releases from seven cities by residential population and those from seven parks and beaches by annual visitation while assigning distinct Stokes numbers to particles from the two source groups. Our findings reveal contrasting seasonal patterns of particle transport and spreading. Despite higher lake-averaged surface kinetic energy and broader offshore spreading, reflected in larger summed dispersion-ellipse areas in summer, particles from many release sites exhibit greater mean-square displacement in winter, when persistent eastward currents favor long-distance transport along the southern shoreline. Three-month simulations suggest a northeastward shift in particle accumulation from the southern and eastern shorelines in late fall to the eastern basin by the end of winter, with broader lake-wide dispersal in spring and summer. Comparisons with Nurdle Patrol observations obtained through NOAA show positive correlations between simulated nearshore occupancy and observed regional nurdle abundance, providing preliminary observational support for the modeled accumulation patterns. These findings highlight the distinct roles of seasonal circulation in governing particle transport, spreading, and accumulation in large freshwater lakes.

\end{abstract}

\maketitle

\section{Introduction}

The widespread occurrence of microplastics and larger plastic debris in the Laurentian Great Lakes presents a growing challenge for environmental scientists and coastal managers \cite{eriksen2013microplastic,driedger2015plastic}. Nearly 10,000 metric tonnes of plastic debris are estimated to enter the Great Lakes annually \cite{HoffmanHittinger2017}. Lake Ontario is surrounded by densely populated urban centers, including the Greater Toronto Area (population $\sim$6.5 million), Hamilton ($\sim$820,000), and Rochester ($\sim$210,000) \cite{statcan2021,austin2014great}. Urban runoff and wastewater discharge represent important pathways for microplastics to enter Lake Ontario and other Laurentian Great Lakes \cite{Grbic2020,Baldwin2016Tributaries,Yu2024Sources}. Surface trawls conducted in 2013 detected plastic in all 22 samples collected across Lake Ontario and its outlet, with some of the highest abundances recorded near the Niagara River, Toronto, and the outlet of Lake Ontario into the St. Lawrence River \cite{mason2020pelagic}. Previous Lagrangian studies have used coastal population distributions or releases from coastal cities to represent land-based plastic inputs \cite{HoffmanHittinger2017,Li2023}, with the number of simulated microplastic particles released from individual cities scaled in proportion to their populations \cite{Yu2018Occurrence}. However, residential population alone does not capture the intensity of recreational activities along the shoreline. Visitors to parks and beaches may also contribute to local plastic contamination \cite{Jaubet2021,Vincent2017Beaches}, while these environments can simultaneously serve as accumulation zones for plastic debris transported from elsewhere \cite{Cohen2022,Ballent2016,Corcoran2015,costello2020dunes}. Beach visitation has been linked to increased macrolitter abundance \cite{GarcesOrdonez2020Tourism,Brabo2026BeachLitter}, and tourism intensity has recently been used to weight simulated releases of floating macroplastic debris from recreational beaches \cite{Papaioannou2026TouristLitter}. Urban population and annual park and beach visitation therefore provide complementary indicators of potential plastic inputs from urban and recreational sources, respectively. However, few Lagrangian studies of plastic dispersal in Lake Ontario have combined these two source-weighting approaches while accounting for differences in particle inertia between microplastics and larger plastic debris.

Understanding where microplastics and larger plastic debris accumulate is important for assessing their potential impacts on aquatic ecosystems and human health. In aquatic environments, ingested microplastics cause gastrointestinal blockages, oxidative stress, and heightened mortality in fish \cite{frontiers2022, wright2013physical}. The occurrence of microplastics in drinking water and edible fish tissues raises concerns about potential human exposure through dietary intake \cite{Danopoulos2020Water,acs2025,pmc2023}. In Lake Ontario, anthropogenic particles, including microplastics, have been detected in the gastrointestinal tracts and fillets of recreationally caught fish from Humber Bay near Toronto \cite{Milne2024Fish}. Assessing and mitigating these environmental risks requires an understanding of how large-scale currents and turbulent mixing govern the dispersal and accumulation of floating plastic debris \cite{cable2017distribution,vansebille2020physical}. However, the relative contributions of different release sources to plastic accumulation across Lake Ontario and their seasonal variability remain poorly understood.

Lagrangian particle tracking is widely used to simulate plastic dispersal in the Great Lakes \cite{cable2017distribution,Daily2022Biofouling}, typically combining deterministic advection by large-scale currents with stochastic diffusion representing unresolved turbulent mixing \cite{vansebille2020physical}. Hourly surface current nowcasts from the Lake Ontario Operational Forecast System (LOOFS), operated by the National Oceanic and Atmospheric Administration (NOAA), provide time-dependent velocity fields for such simulations \cite{noaa_loofs}. In Lake Ontario, near-inertial oscillations with a characteristic period of approximately 17~h \cite{csanady1967large,Omstedt1994Currents} are superimposed on seasonally varying basin-scale circulation \cite{beletsky1999circulation,Bai2013Climatology}. Unlike the subtropical oceans, where Ekman convergence promotes persistent debris accumulation, the Great Lakes exhibit more transient accumulation patterns as sustained winds can disrupt gyre-like circulation and redistribute debris toward the shoreline \cite{vansebille2020physical,HoffmanHittinger2017}. Lagrangian observations in Lake Ontario have also revealed substantial spatial variability in particle dispersion and strong coastal currents, particularly along the southern shoreline \cite{Pal1998Lagrangian}. Mean-square displacement (MSD) measures the average squared displacement of particles from their initial positions \cite{taylor1921diffusion,LaCasce2008Statistics}, whereas the area of a one-standard-deviation ($1\sigma$) dispersion ellipse characterizes the spatial spreading of a particle cloud about its centroid \cite{ZavalaSanson2017Dispersion,Feng2026LIS}. A particle cloud can therefore travel considerable distances while remaining relatively compact or spread substantially with little displacement of its centroid. However, it remains unclear whether higher lake-averaged surface kinetic energy is associated with greater particle displacement, broader spatial spreading, or both, and how these relationships vary seasonally in Lake Ontario.

In addition to numerical simulations, laboratory experiments and field observations have provided valuable insights into the transport pathways and accumulation patterns of floating plastic debris in the Great Lakes. A laboratory dye experiment using a simplified physical model of Lake Ontario revealed a potential transport pathway from the Niagara River eastward along the southern shoreline toward Oswego, with relatively limited offshore exchange along much of this pathway \cite{mckenna2011heuristic}. More recently, GPS-tracked drifter experiments in Toronto Harbour demonstrated both local retention and long-distance transport of floating debris, with one drifter traveling 290~km across Lake Ontario within 14~days \cite{Semcesen2025}. Similar drifter experiments in Nottawasaga Bay, Lake Huron, demonstrated that floating macroplastic debris can be retained locally or exported from the embayment by strong shore-parallel currents under specific wind conditions \cite{Semcesen2026Drifters}. Shoreline surveys across the Laurentian Great Lakes have also revealed considerable spatial variability in the accumulation of industrial plastic pellets, commonly known as nurdles, with elevated abundances associated with proximity to river mouths and plastic industries \cite{Corcoran2020Pellets}. Previous comparisons between simulated plastic distributions and shoreline observations have demonstrated varying degrees of agreement, highlighting the challenges of relating in-water particle transport to shoreline accumulation \cite{HoffmanHittinger2017,Corcoran2020Pellets,Daily2021Beaching}. More recently, numerical simulations of plastic pellet transport have been compared with observed nurdle distributions along the Sri Lankan coast following the \textit{MV X-Press Pearl} spill \cite{Prasad2025Nurdle}. In the Gulf of Mexico, numerical particle tracking combined with field sampling and chemical characterization of nurdles has also been used to identify potential pollution sources and transport pathways \cite{Cisco2025Nurdle}. Citizen science initiatives such as Nurdle Patrol provide standardized observations of shoreline pellet abundance that are publicly available through NOAA \cite{Tunnell2020Nurdle,Tunnell2022NOAA}. However, the extent to which simulated nearshore particle occupancy reflects observed regional patterns of plastic pellet abundance in Lake Ontario remains insufficiently understood.

To address these gaps, particularly the limited consideration of particle inertia, the combined contributions of urban and recreational sources, and the distinction between particle displacement and spatial spreading, we investigate how release location and seasonal circulation jointly influence the dispersal of microplastics and larger plastic debris in Lake Ontario over two complete seasonal cycles (December 2024--November 2026). Combining hydrodynamic analysis with Lagrangian particle tracking, we incorporate both residential population and annual park and beach visitation to represent potential plastic inputs to Lake Ontario. We further distinguish urban and recreational sources by assigning particles different inertial properties, corresponding to distinct Stokes numbers, to represent microplastics and larger plastic debris, respectively. Using this framework, we examine how particle transport and spatial spreading vary among the 14 urban and recreational release sites and across seasons, with particular emphasis on their relationship to lake-averaged surface kinetic energy. We further assess whether simulated patterns of nearshore particle occupancy are consistent with regional variations in shoreline nurdle abundance observed by Nurdle Patrol.

\section{Methods}

\subsection{Hydrodynamic Data and Surface Flow Analysis}
Hourly surface velocity nowcasts from NOAA's LOOFS were obtained through the NOAA Open Data Dissemination Program on Amazon Web Services (AWS) \cite{noaa_loofs}. The dataset spans two complete seasonal cycles from December 2024 to November 2026. These nowcasts, generated using the Finite Volume Community Ocean Model (FVCOM), were used to characterize surface circulation and kinetic energy and to drive the Lagrangian particle simulations. August and December 2025 were selected to illustrate contrasting circulation and particle transport patterns under late-summer and winter conditions, respectively.

To reduce the influence of coastal boundary currents, the offshore analysis domain was restricted to waters at least 15~km from the shoreline (Fig.~\ref{fig:flow}(a)). Hourly offshore circulation was calculated on a regular $201\times201$ grid by integrating the surface relative vorticity over this domain, $\Gamma(t)=\iint_{A_{\mathrm{offshore}}} (\partial v/\partial x-\partial u/\partial y)\,dA$, where $u$ and $v$ are the eastward and northward surface velocity components, respectively. Positive and negative values of $\Gamma$ indicate net counterclockwise and clockwise circulation, respectively (Fig.~\ref{fig:flow}(b)). A fast Fourier transform (FFT) was applied to each month's demeaned hourly offshore circulation time series, and the dominant oscillation period was identified as the period of maximum spectral amplitude within the 2--24~h range (Supplementary Fig.~S1). The derivation of the theoretical inertial period ($T_I$) and the calculation of surface relative vorticity are described in the Supplementary Information (Supplementary Section 1.A and Fig.~S2).

The eastward ($u$) and northward ($v$) surface velocity components at the native model cell centers were linearly interpolated onto a regular $200\times200$ longitude--latitude grid using Delaunay triangulation, with land cells excluded using a water mask. Surface current speed was calculated as $\sqrt{u^2+v^2}$. To quantify seasonal variations in surface flow intensity, surface kinetic energy per unit mass was calculated at each native model cell center as $K = \frac{1}{2}(u^2+v^2)$. The resulting scalar field was linearly interpolated onto the regular analysis grid and spatially averaged over the lake surface using weights proportional to the cosine of latitude to account for variations in grid-cell area. Details of the backward finite-time Lyapunov exponent (FTLE) calculations are provided in Supplementary Information (Supplementary Section 1.B and Fig.~S3).

Hourly meteorological variables were obtained from the ERA5 reanalysis dataset, including 2-m air temperature, 10-m wind components, and total precipitation \cite{hersbach2018era5}. Lake-wide averages were calculated using grid-cell area weighting. Monthly mean wind direction was derived from the averaged horizontal wind components, and precipitation was expressed as a mean daily rate. Standard errors of monthly mean surface kinetic energy and meteorological variables were estimated using 24-h temporal blocks (Fig.~\ref{fig:flow}(g)).

\subsection{Particle Tracking and Dispersal Metrics}
For each monthly or seasonal release, 10,000 particles were distributed among the 14 release sites shown in Fig.~1(a), with 5,000 allocated among seven cities in proportion to their residential populations \cite{Yu2018Occurrence} and 5,000 among seven parks and beaches in proportion to their annual visitor counts in 2025. The latter allocation was motivated by the observed relationship between recreational activities and macrolitter abundance \cite{GarcesOrdonez2020Tourism,Brabo2026BeachLitter} and previous tourism-based particle release models \cite{Papaioannou2026TouristLitter}. Source-specific allocations are provided in the Supplementary Information (Supplementary Section 1.C and Fig.~S4). For city releases, we considered microplastic-sized beads ($0.5$--$1~\mathrm{mm}$
in diameter) with $\tau_p=10^{-5}~\mathrm{h}$, $R=2/3$, and $\mathrm{St}\approx5.78\times10^{-7}$, whereas for park and beach releases, we considered an idealized inertial representation of larger plastic debris, such as half-filled plastic water bottles with a characteristic
size of order $10~\mathrm{cm}$, with $\tau_p=10^{-1}~\mathrm{h}$, $R=1$, and $\mathrm{St}\approx5.78\times10^{-3}$. Here, $\tau_p$ and $R$ denote the particle response time and the particle--fluid mass-ratio parameter, respectively, with $R=2\rho_f/(\rho_f+2\rho_p)$, where $\rho_f$ and $\rho_p$ are the fluid and particle densities. The Stokes number is defined as $\mathrm{St}=\tau_p/T_f$, where the local inertial period ($T_f=T_I\approx17.3~\mathrm{h}$) is adopted as the characteristic flow timescale. The resulting Stokes numbers differ by four orders of magnitude between microplastics and larger plastic debris. These simulations represent horizontal transport by the modeled surface flow and exclude particle-specific sinking, changes in buoyancy, and direct windage. The deterministic particle velocity was prescribed as
$\mathbf{v}_p = \mathbf{u} + \tau_p
\left(\frac{3R}{2}-1\right)\frac{D\mathbf{u}}{Dt}$
and
$\frac{D\mathbf{u}}{Dt} =
\frac{\partial\mathbf{u}}{\partial t}
+ (\mathbf{u}\cdot\nabla)\mathbf{u}$,
where $\mathbf{u}$ is the modeled surface velocity and material
acceleration was estimated using finite differences of the interpolated
velocity field.

Particle trajectories were integrated using a forward-Euler scheme with a time step of $\Delta t=1~\mathrm{h}$ and a horizontal diffusion coefficient of $D=5~\mathrm{m^2\,s^{-1}}$ \cite{vansebille2020physical}. For both monthly and continuous seasonal simulations, particles were initialized at the nearest wet grid point to each release site. At each time step, independent Gaussian increments were applied to longitude and latitude, with a common angular standard deviation obtained by converting $\sqrt{2D\Delta t}$ to degrees using approximately 111~km per degree of latitude. Because one degree of longitude spans a shorter distance than one degree of latitude at Lake Ontario, the resulting random displacement variance was smaller in the east--west direction than in the north--south direction. Proposed steps ending outside the water mask were rejected, and particles retained their preceding positions.

To account for variability associated with release timing, particles were released independently at four circulation phases during the first complete offshore circulation cycle of each month: the peak, downward midpoint, valley, and upward midpoint. The valley was identified as the minimum circulation between the first two successive peaks, and the midpoints were defined as the times closest to the halfway circulation value between adjacent extrema. Each particle population was tracked through the end of the month. For each source, horizontal mean-square displacement (MSD) was calculated as $\mathrm{MSD}(t)=N^{-1}\sum_{i=1}^{N} \left\|\mathbf{x}_i(t)-\mathbf{x}_i(0)\right\|^2$, where $N$ is the number of particles and $\mathbf{x}_i(t)$ denotes the horizontal position of particle $i$ in kilometers. Particle spreading was characterized by the $1\sigma$ dispersion-ellipse area, $A_{1\sigma}(t)=\pi\sqrt{\lambda_1(t)\lambda_2(t)}$, where $\lambda_1$ and $\lambda_2$ are the eigenvalues of the sample covariance matrix of horizontal particle positions. Both source-specific MSD and $1\sigma$ dispersion ellipse area characterize particle transport and spatial spreading without directly weighting the results by the number of particles released from each source, although smaller particle populations may introduce greater sampling uncertainty. For the time-dependent MSD curves, the standard error of the mean (SEM) was calculated across particles from each source. For monthly comparisons, month-end MSD and $1\sigma$ dispersion-ellipse area were averaged across the four circulation phases for each source. The corresponding sums across all 14 sources were calculated within each phase before averaging across phases. Error bars represent $\pm1$ SEM across the four phases.

\subsection{Seasonal Nearshore Particle-Events and Comparison with Nurdle Patrol observations obtained through NOAA}

Each seasonal year comprised four three-month periods beginning in December, March, June, and September. For each season, one particle cohort was released at the first offshore circulation peak of the first month and tracked continuously through the end of the third month. Both season-end distributions and cumulative hourly particle positions were examined. Starting 1~h after release, we counted each finite hourly particle position within the model water mask as one particle-event. A particle could contribute multiple events in the same location over successive hours. For the lake-wide map, we summed these events by release source in bins spanning five grid cells in longitude and ten in latitude. We classified events within 3~km of the modeled shoreline as nearshore particle-events. To map nearshore particle-event density (particle-events~km$^{-2}$), we divided the nearshore event count in each original grid cell by its area.

The Lake Ontario shoreline was divided into five detection regions (\textit{Canada West}, \textit{Canada Central}, \textit{Canada East}, \textit{US West}, and \textit{US East}) based on shoreline morphology, wave exposure, and regional transport characteristics \citep{ECCC2022LakeOntarioNearshore,Chu2014,Hlevca2025,Makarewicz2012}. Detailed regional boundaries and assignment procedures are provided in the Supplementary Information (Supplementary Section 1.D). Shoreline observations were obtained from Nurdle Patrol records distributed through the NOAA Marine Microplastics portal and restricted to the 2025 seasonal year (December 2024--November 2025). The comparison used the reported standardized abundance, expressed as nurdles per person per 10~min. Records with valid dates, coordinates, sampling effort, and nonnegative standardized abundance within 3~km of the modeled shoreline were retained. Named river, creek, canal, and other identified non-lake sites were excluded using a conservative site-name filter. Both simulated nearshore particle-events and retained observations were assigned to the corresponding detection region based on the nearest modeled shoreline segment, with island shorelines assigned to the region of the nearest outer-shore segment. Only positive observations were displayed on the logarithmic-scale map, whereas recorded zeros were retained in the statistical analysis.

Within each detection region, nearby survey locations were grouped into sites using complete-linkage clustering with a maximum cluster diameter of 0.5~km. For each comparison period, repeated observations at each site were summarized by their median, and regional abundance was calculated as the median of these site medians, giving equal weight to each sampled site. Comparisons were conducted separately for spring 2025 (March--May) and the full 2025 seasonal year (December 2024--November 2025), with site medians recalculated for each period.

Simulated nearshore occupancy per unit shoreline length for region $r$ and comparison period $P$ was calculated as
$O_{r,P} = \frac{\sum_{s \in P} E_{r,s}}{L_r \sum_{s \in P} N_s H_s}$, where $E_{r,s}$ is the total number of nearshore particle-events in region $r$ during season $s$, $N_s$ is the total number of particles released across all 14 sources at the beginning of season $s$ ($N_s=10{,}000$), $H_s$ is the number of saved hourly positions per particle during season $s$, and $L_r$ is the regional shoreline length in kilometers. The summation includes spring alone for the spring comparison and all four seasons for the full-year comparison.

Spearman's rank correlation coefficient ($\rho$) was calculated separately for each comparison period across regions with at least three sampled sites and valid simulation results, provided that at least three regions were eligible and neither variable was constant. Missing observations were not treated as zeros.

\section{Results and Discussion}

\begin{figure}[htbp]
    \centering
    \includegraphics[width=1\linewidth]{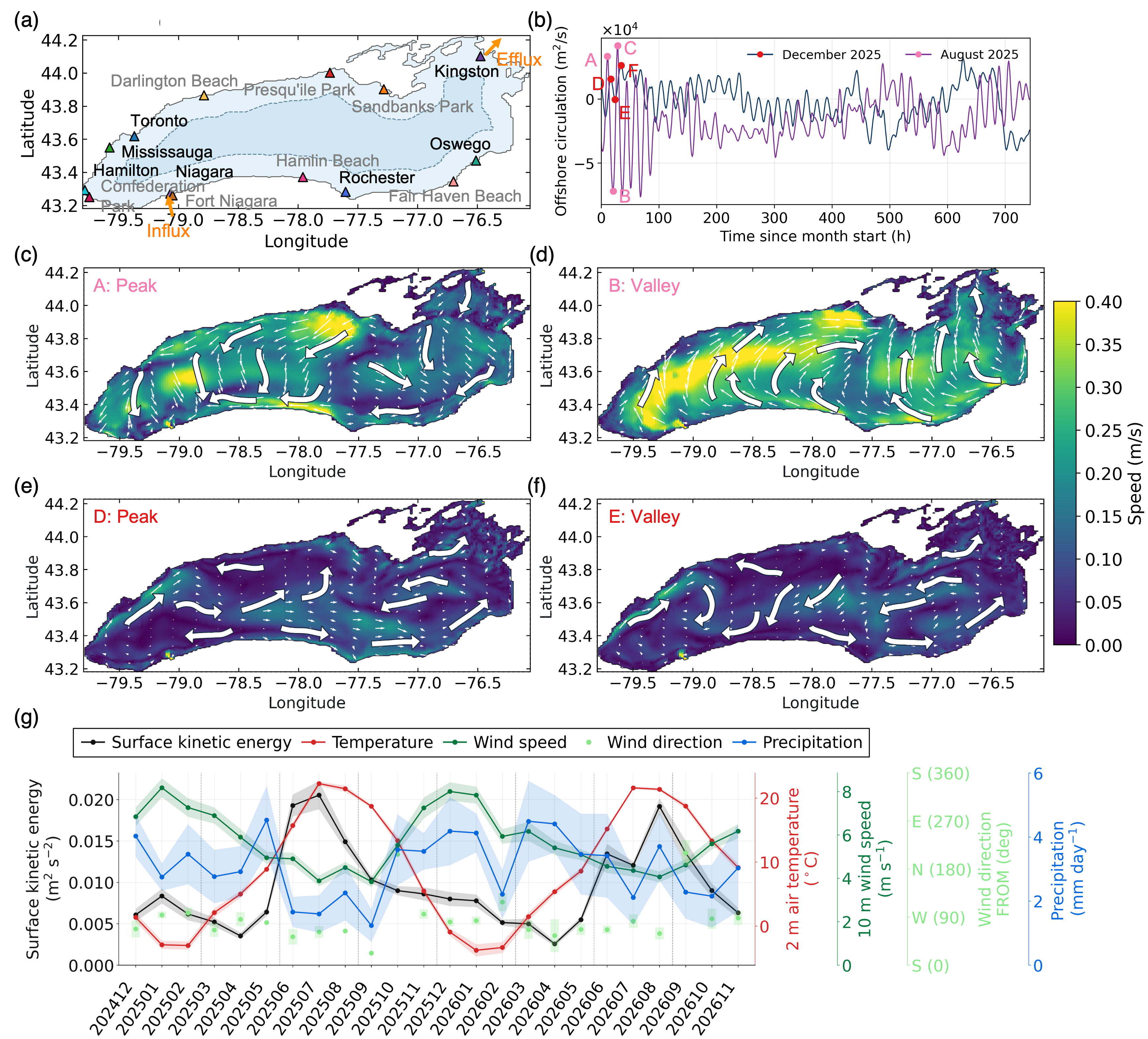}
    \caption{\textit{Release locations, offshore analysis domain, and surface circulation and hydrometeorological variability in Lake Ontario.}
    (a) Geographic distribution of the 14 particle release sites, indicated by colored triangles. Particle releases from the seven cities and the seven parks and beaches were weighted by residential population and annual visitation, respectively.
    (b) Hourly offshore circulation in August (purple) and December (dark blue) 2025, calculated by integrating surface relative vorticity over the offshore domain delineated by the dashed boundary in (a), at least 15~km from shore. Positive and negative values indicate net counterclockwise and clockwise circulation, respectively. Pink (A--C) and red (D--F) markers indicate a circulation peak, the subsequent valley, and the next peak in August and December, respectively.
    (c--f) Instantaneous surface velocity fields corresponding to the circulation peaks and valleys marked in (b) for August (A and B) and December (D and E) 2025, respectively. Color shading indicates surface current speed, and small white arrows indicate local flow direction and relative magnitude. Large outlined arrows highlight the direction of instantaneous streamlines at 12 fixed locations, with their lengths chosen for visual clarity.
    (g) Monthly variations in lake-averaged surface kinetic energy, 2-m air temperature, 10-m wind speed, wind direction, and daily precipitation rate from December 2024 to November 2026. Shaded bands represent $\pm 1$ standard error of the monthly mean, estimated using 24-h temporal blocks. Vertical dashed lines separate meteorological seasons.
    }
    \label{fig:flow}
\end{figure}

The primary inflow to Lake Ontario originates from Lake Erie via the Niagara River at the western end of the lake, while the outflow enters the St.~Lawrence River near Kingston in the northeast and ultimately reaches the Atlantic Ocean (Fig.~\ref{fig:flow}(a)). The momentum associated with this throughflow, together with the influence of Earth's rotation, contributes to the predominantly cyclonic (counterclockwise) mean circulation of the basin. In the Northern Hemisphere, the Coriolis force deflects moving water to the right, favoring the development of an eastward coastal current along the southern shoreline, consistent with the southern limb of the cyclonic circulation.

The net offshore circulation exhibits pronounced oscillations and periodically reverses direction. In both August and December 2025, offshore circulation in Lake Ontario exhibited a characteristic oscillation period of approximately 17~h (Fig.~\ref{fig:flow}(b)). The corresponding circulation spectra are provided in the Supplementary Information (Supplementary Fig.~S1). This period closely matches the local inertial period of approximately 17.3~h, consistent with previous observations of near-inertial motions in Lake Ontario~\cite{mortimer1971large}. The first complete offshore circulation cycle lasted 18~h in both August (A--C) and December (D--F), measured between successive circulation peaks (Fig.~\ref{fig:flow}(b)). During each cycle, the net offshore circulation transitioned from counterclockwise to clockwise and then back to counterclockwise. This reversal was particularly pronounced in August (B), whereas the circulation dropped only slightly below zero in December (E).

In August, currents along the southern shoreline between the Niagara and Rochester release sites (Fig.~\ref{fig:flow}(a)) were predominantly westward at both the peak and the valley of the representative circulation cycle (Fig.~\ref{fig:flow}(c,d)). Over much of the western basin interior, currents shifted from southward to northward between these two phases. In December, currents along the same stretch of the southern shoreline were predominantly eastward at both the circulation peak and valley. In contrast, the flow near the center of the lake shifted from eastward at the peak to westward at the valley (Fig.~\ref{fig:flow}(e,f)). The persistent eastward nearshore flow is consistent with the stronger westerly winds in December compared with August (Fig.~\ref{fig:flow}(g)). These differences indicate that reversals in net offshore circulation do not necessarily coincide with reversals in nearshore currents. Supplementary Fig.~S2 shows the spatial distribution of surface relative vorticity at the four times corresponding to Fig.~\ref{fig:flow}(c)--(f). The backward finite-time Lyapunov exponent (FTLE) fields in Supplementary Fig.~S3 show how the average stretching rate varied across the lake over the preceding 17~h, approximately one local inertial period \cite{haller2015lagrangian}.

The monthly records from December 2024 to November 2026 reveal a pronounced seasonal cycle in lake-averaged surface kinetic energy (Fig.~\ref{fig:flow}(g)). Kinetic energy generally increased from spring to summer and declined toward winter, broadly following the seasonal variation in air temperature. Monthly mean kinetic energy reached a minimum in April of both years and peaked in July 2025 and August 2026. Surface kinetic energy was positively correlated with air temperature at both hourly and monthly timescales (Fig.~S5).

\begin{figure*}[htbp]
    \centering
    \includegraphics[width=0.97\textwidth]{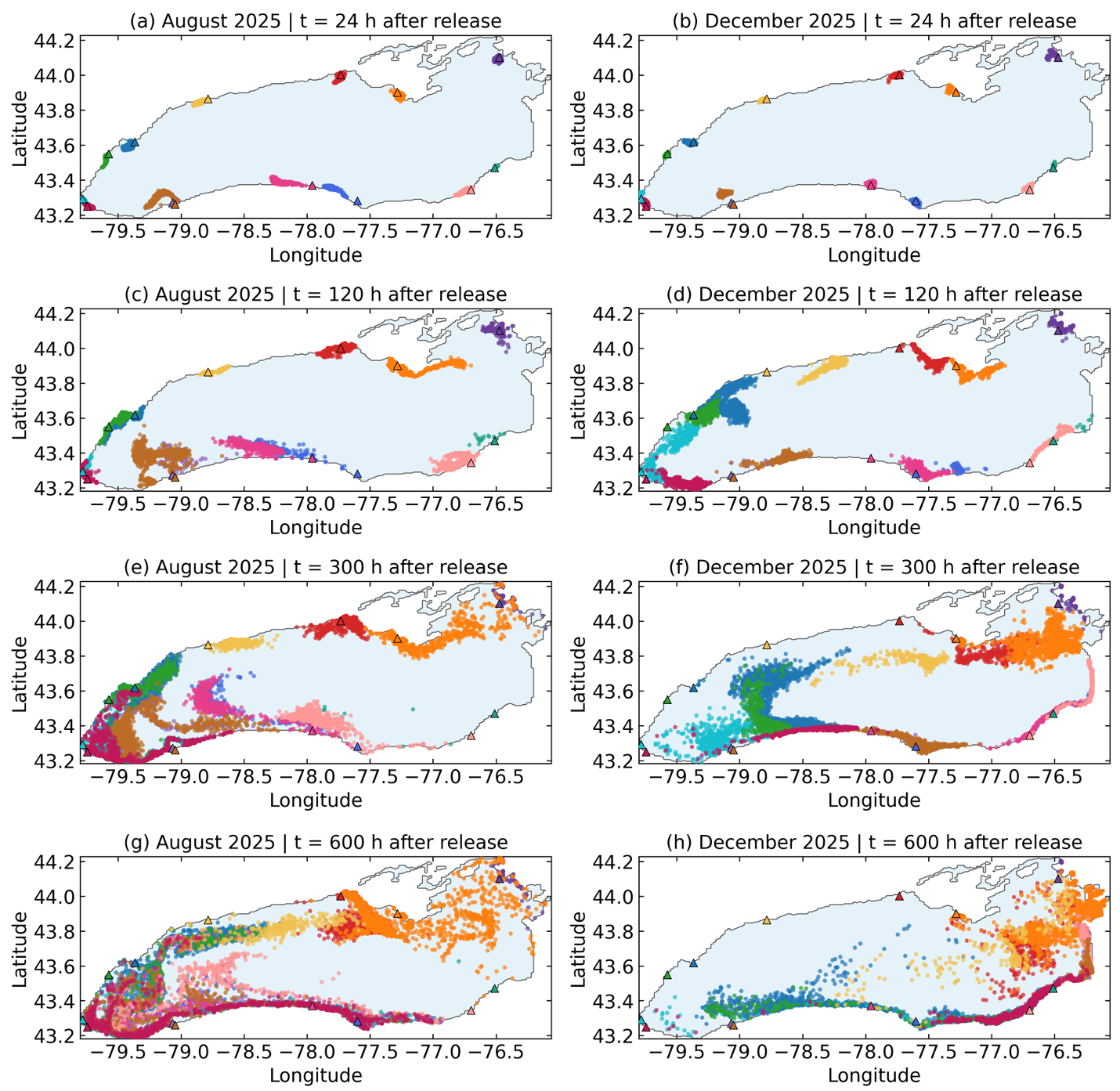}
    \caption{\textit{Comparison of particle dispersal in August and December 2025.} The left column, panels (a), (c), (e), and (g), shows August; the right column, panels (b), (d), (f), and (h), shows December. Rows correspond to 24, 120, 300, and 600~h after release, from top to bottom. Particle colors identify the seven city sources and seven park/beach Particle colors identify the seven city sources and seven park/beach sources shown in Fig.~\ref{fig:flow}(a), and triangles mark their respective release locations. For each month, particles were released at the first offshore circulation peak, and the same particle populations were tracked throughout the simulation. The corresponding animations are provided as Supplementary Videos S1 and S2 for August and December 2025, respectively.}
    \label{fig:particles}
\end{figure*}

Although lake-averaged surface kinetic energy exhibits a pronounced summer maximum, the net displacement of particles depends on both the magnitude and directional persistence of the currents encountered along their trajectories. The simulated particle trajectories reveal contrasting transport pathways in August and December 2025 (Fig.~\ref{fig:particles}). At 24~h after release, most particles remained relatively close to their release sites in both months (Fig.~\ref{fig:particles}). By 120~h, distinct differences in alongshore transport had emerged, particularly for particles released from Rochester and Hamlin Beach, which traveled predominantly westward in August and eastward in December (Fig.~\ref{fig:particles}(c,d)). These contrasting transport directions are consistent with the nearshore currents shown in Fig.~\ref{fig:flow}(c--f). At 300 and 600~h, the August particle populations exhibited broader offshore spreading, with substantial redistribution into the western and central basins (Fig.~\ref{fig:particles}(e,g)). In contrast, the December particle distributions were characterized by pronounced eastward transport along the southern shoreline and greater accumulation in the eastern basin (Fig.~\ref{fig:particles}(f,h)). However, most particles released from sites along the northeastern shoreline, such as Presqu'ile Park and Sandbanks Park, followed a more direct eastward pathway toward the eastern basin, bypassing the southern shoreline. Supplementary Material Fig.~S6 shows the east--west and north--south components of mean particle drift for each release source in August and December 2025.

To examine how differences in particle size and density affect dispersal, we repeated the August and December 2025 simulations by assigning the microplastic values of the response time ($\tau_p$) and particle--fluid mass-ratio parameter ($R$) to particles from all 14 release sites, while keeping all other simulation conditions unchanged. This modification affected only the seven park and beach sources, as particles released from cities were already assigned microplastic properties. At these seven sites, microplastics and larger plastic debris exhibited broadly similar transport pathways and spatial distributions (Supplementary Material Figs.~S7 and~S8). Both particle types exhibited predominantly eastward transport along the southern shoreline in December and broader spatial spreading across the western and central basins in August. These similarities suggest that lake circulation was the dominant factor governing the dispersal of both microplastics and larger plastic debris, with particle inertia playing a secondary role within the parameter range considered.

\begin{figure}[htbp]
    \centering
    \includegraphics[width=0.99\linewidth]{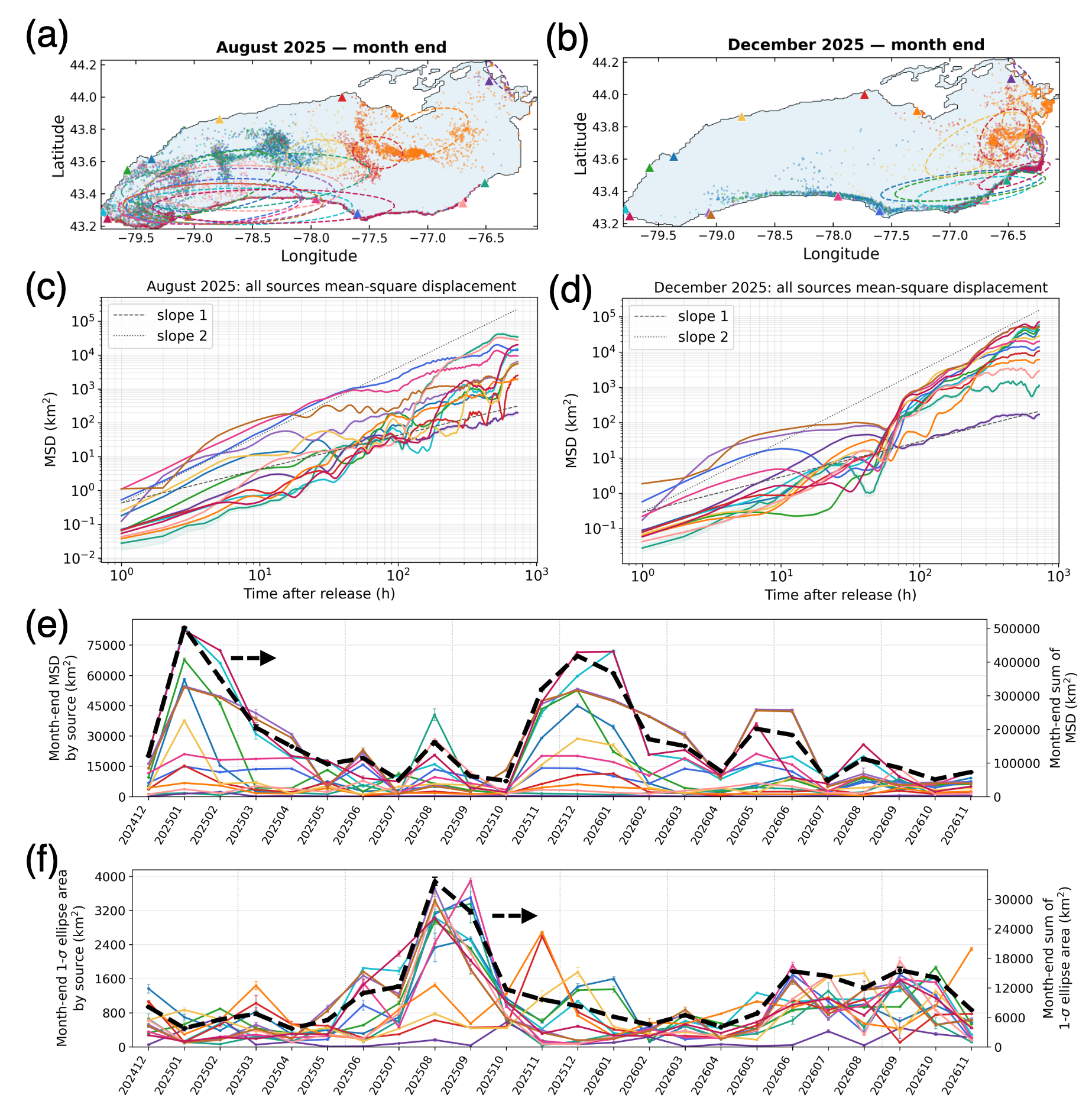}
    \caption{\textit{Seasonal and intermonthly variability in particle transport and spreading in Lake Ontario.}
    (a,b) Month-end particle distributions following releases at the first offshore circulation peak in August and December 2025, respectively. Colored dots represent individual particle positions, triangles indicate the 14 release sites, and dashed ellipses represent the source-specific $1\sigma$ covariance ellipses.
    (c,d) Temporal evolution of horizontal mean-square displacement (MSD) following the corresponding releases, shown on logarithmic scales. Shaded bands indicate $\pm 1$ standard error of the mean (SEM) across particles from each source. Dashed and dotted reference lines indicate diffusive ($\mathrm{MSD}\propto t$) and ballistic ($\mathrm{MSD}\propto t^2$) scaling, respectively.
    (e,f) Monthly variations in month-end horizontal MSD and $1\sigma$ dispersion-ellipse area, respectively, from December 2024 to November 2026. Colored solid lines (left axes) represent source-specific month-end values averaged across the four circulation phases at release. Black dashed lines (right axes, indicated by arrows) represent the sum of the corresponding metrics across all 14 sources. Error bars indicate $\pm 1$ SEM across circulation phases. Vertical dotted lines separate consecutive seasons. Source colors are consistent across all panels and correspond to those in Fig.~\ref{fig:particles}.}
    \label{fig:msd}
\end{figure}

The month-end $1\sigma$ dispersion ellipses further illustrate the contrasting spatial extent and orientation of particle clouds (Fig.~\ref{fig:msd}(a,b)). In August, several ellipses expand and overlap across the western and central basins. In December, several ellipses are elongated along the southern shoreline, indicating pronounced alongshore transport with comparatively limited cross-shore spreading. The corresponding month-end particle distributions and $1\sigma$ dispersion ellipses for all 24 months from December 2024 to November 2026 are shown in Fig.~S9 of the Supplementary Material.

The corresponding mean-square displacement (MSD) curves reveal distinct temporal patterns of particle transport between the two months (Fig.~\ref{fig:msd}(c,d)). In August, the MSD curves exhibit considerable variability among sources, with intervals of slower growth, flattening, and renewed increases occurring at different times. In December, many particle populations exhibit a sharp and nearly simultaneous increase in MSD approximately 50--80~h after release, with local slopes exceeding the ballistic scaling of $\mathrm{MSD}\propto t^2$. This transient super-ballistic growth is consistent with rapid particle acceleration and may be enhanced by shear dispersion as particles encounter strong velocity gradients associated with the eastward coastal jet. At later times, several particle populations exhibit approximately ballistic growth, consistent with sustained advective transport along the southern shoreline.

The monthly comparisons over the two-year study period further demonstrate the contrasting seasonal dependence of particle transport and spreading (Fig.~\ref{fig:msd}(e,f)). For many release sites, month-end MSD is generally higher during winter, particularly for Hamilton, Mississauga, Toronto, and Confederation Park. The summed month-end MSD across all 14 sources also exhibits pronounced winter maxima, particularly in January 2025 and December 2025. In contrast, the summed month-end $1\sigma$ ellipse area generally increases during summer and remains elevated into early fall, with a prominent maximum in August 2025. The seasonal response of individual particle clouds remains source-dependent. For example, Niagara and Fort Niagara exhibit their largest month-end ellipse areas in August 2025, whereas Toronto exhibits its maximum in September 2025. These distinct seasonal patterns highlight the difference between particle transport and particle-cloud spreading. MSD incorporates both the translation of the particle-cloud centroid and the spreading of particles relative to their initial positions, whereas the $1\sigma$ ellipse area characterizes the spatial extent of the cloud about its centroid. This distinction is particularly evident in January 2025, when the summed MSD reached its maximum while the summed dispersion-ellipse area remained among the lowest values of the study period.

Short-term meteorological variability was also associated with differences in particle dispersal. In November 2025, the mean MSD at 120~h after release was greater in the strong-wind case than in the low-wind case for all 14 sources, while the mean $1\sigma$ dispersion-ellipse area was greater for 13 of the 14 sources (Supplementary Material Fig.~S10). These results suggest that variations in wind conditions within the same season may substantially influence particle transport and spreading.

\begin{figure}[htbp]
    \centering
    \includegraphics[width=1\linewidth]{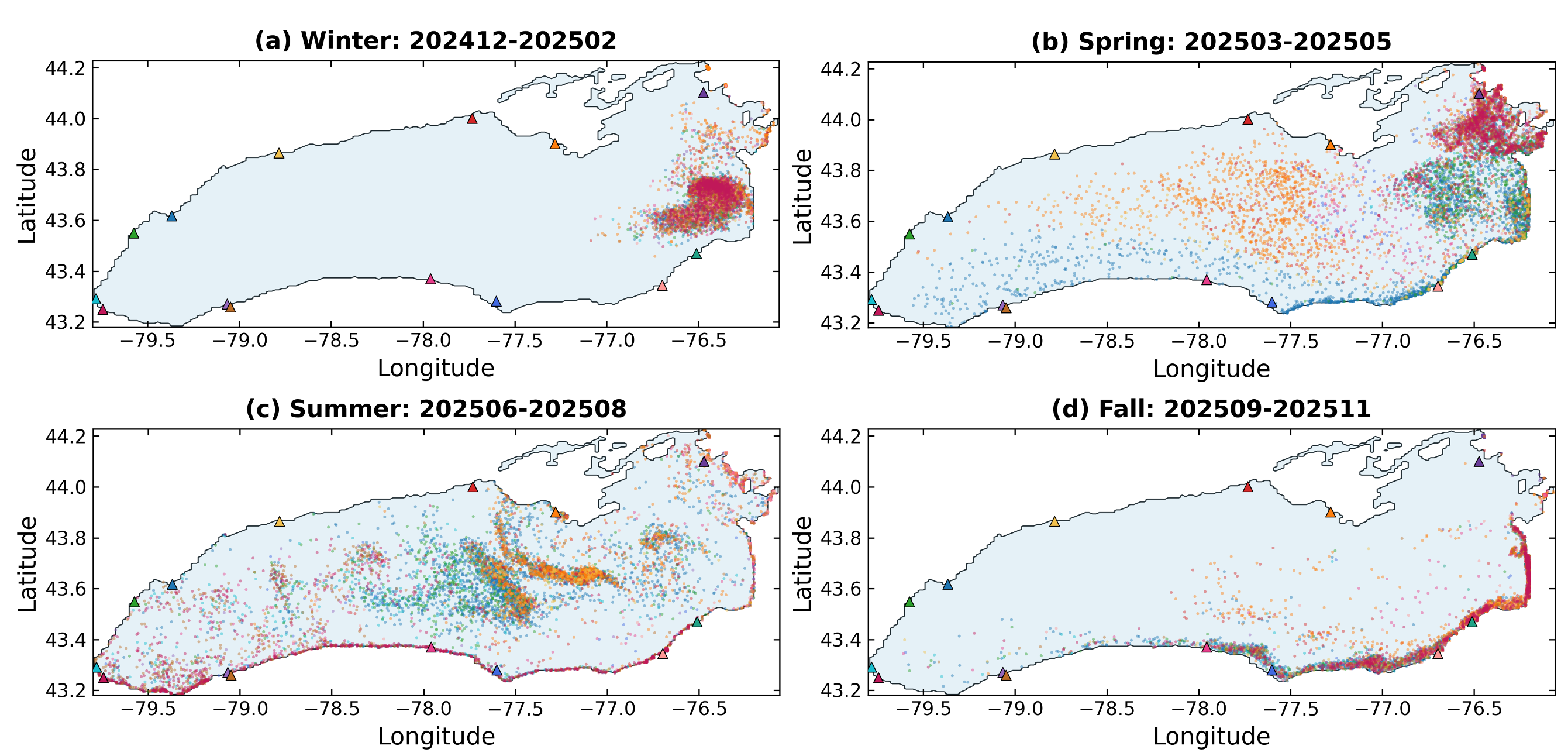}
    \caption{\textit{Seasonal distributions of simulated particles in Lake Ontario at the end of three-month tracking periods during the 2025 seasonal year (December 2024--November 2025).} (a) Winter (December 2024--February 2025), (b) spring (March--May 2025), (c) summer (June--August 2025), and (d) fall (September--November 2025). For each season, particles were released at the first offshore circulation peak of the first month and tracked continuously through the end of the third month. Colored dots represent individual particle positions at the end of each season, and triangles indicate the 14 release sites. Colors identify the seven city and seven park/beach sources, consistent with Fig.~\ref{fig:flow}(a). }
\label{fig:endmonth}
    \label{fig:endmonth}
\end{figure}

To examine whether these seasonal differences persist over longer timescales, particles were tracked continuously for three months in each season (Fig.~\ref{fig:endmonth}). During winter, particles from multiple sources were rapidly transported eastward along the southern shoreline and became concentrated in the eastern basin, particularly near the southeastern shoreline, by the end of the season (Fig.~\ref{fig:endmonth}(a)). In summer, particles were more widely distributed across the lake, with substantial spreading into the western and central basins (Fig.~\ref{fig:endmonth}(c)). The spring and fall distributions suggest transitions toward the summer and winter transport patterns, respectively. In spring, although substantial particle accumulation persisted in the eastern basin, particle distributions extended westward across much of the lake (Fig.~\ref{fig:endmonth}(b)), approaching the broader dispersal pattern observed in summer. In fall, particles accumulated primarily along the southern and eastern shorelines (Fig.~\ref{fig:endmonth}(d)). These contrasting summer and winter transport patterns are consistent with the seasonal differences in particle transport and spreading identified in Fig.~\ref{fig:msd}. Similar seasonal patterns were observed in 2026, although particle accumulation along the southeastern shoreline was more pronounced in summer 2026 than in summer 2025 (Supplementary Material Fig.~S11).

\begin{figure}[htbp]
    \centering
    \includegraphics[width=1\linewidth]{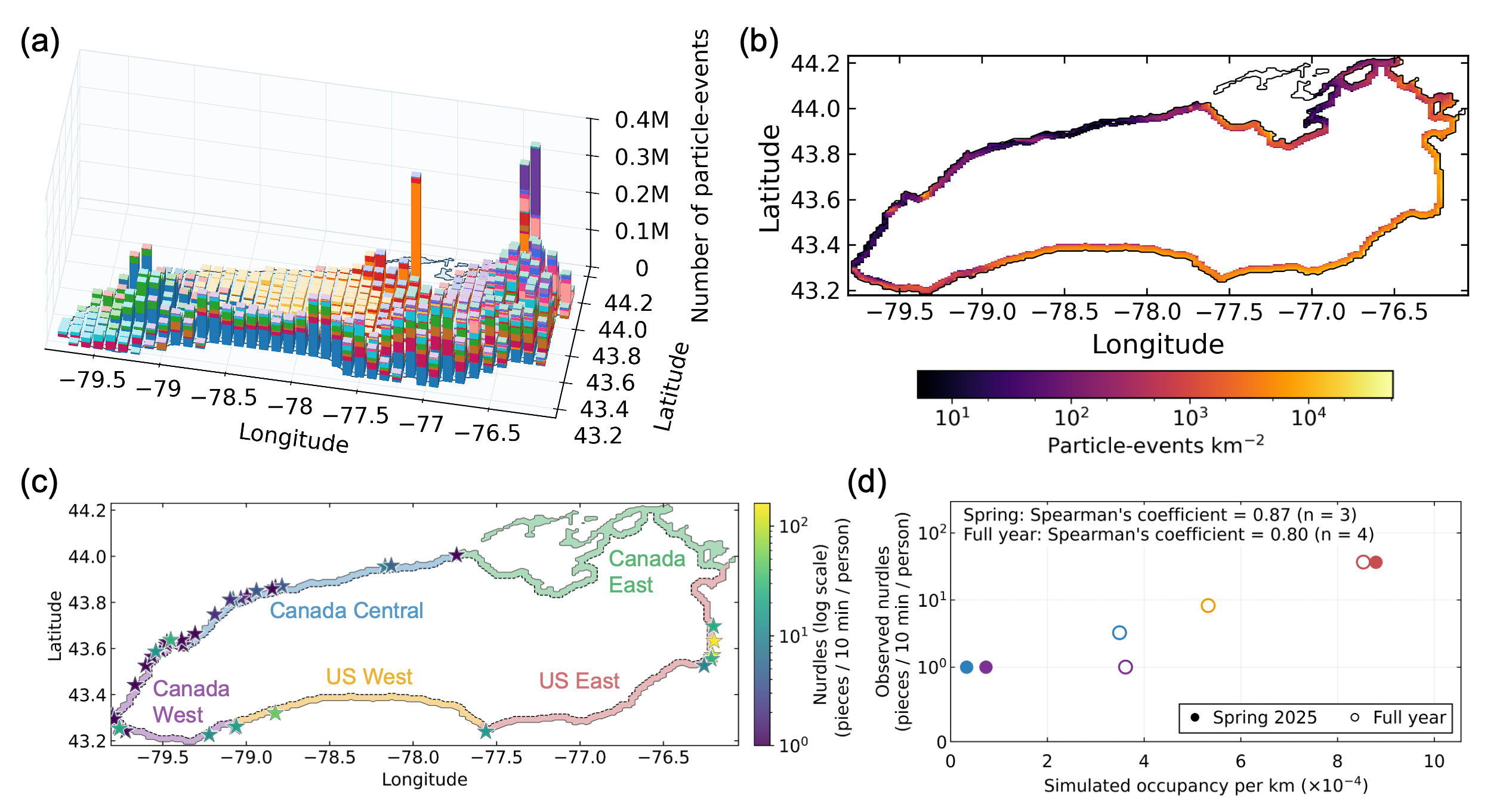}
    \caption{\textit{Simulated particle occupancy and comparison with Nurdle Patrol observations obtained through NOAA.}
    (a) Lake-wide particle-event counts in spring 2025 (March--May). Each saved hourly particle position counts as one event. Bar heights show cumulative counts in blocks of $5\times10$ model grid cells, and colored segments show contributions from the 14 release sites, following the color scheme in Fig.~\ref{fig:flow}(a). (b) Cumulative particle-event density (particle-events~km$^{-2}$) within 3~km of the shoreline in spring 2025, shown on a logarithmic color scale. (c) Nurdle Patrol observations obtained through NOAA for the 2025 seasonal year (December 2024--November 2025). Stars mark surveys with positive counts, and their colors indicate standardized abundance (nurdles per person per 10~min) on a logarithmic scale. Colored shoreline bands delineate the five detection regions. (d) Observed regional nurdle abundance (median of site medians) versus simulated nearshore occupancy per kilometer of shoreline for spring 2025 (filled circles) and the full seasonal year (open circles). Circle colors correspond to the regions in (c). For each period, $n$ denotes the number of regions included in the Spearman rank correlation.}
    \label{fig:nurdle}
\end{figure}

To complement the season-end distributions, we mapped cumulative particle-event counts by release source across Lake Ontario in spring 2025 (Fig.~\ref{fig:nurdle}(a)). The highest cumulative counts occurred near Kingston and Sandbanks Park. Multiple release sources contributed substantially to particle occupancy near Kingston, whereas particles released locally dominated the accumulation near Sandbanks Park. Particles released from Toronto and other sites along the northern shoreline also contributed to particle accumulation along the southern shoreline. Across the two seasonal cycles, Toronto consistently dominated much of the western basin (Supplementary Material, Figs.~S12 and~S13). The area dominated by Sandbanks Park expanded westward into the central basin in spring and reached its greatest extent in fall, accounting for 36--40\% of occupied spatial bins compared with 12--15\% in winter. Within the 3-km nearshore zone, cumulative particle-event densities were highest along much of the southern and eastern shorelines and comparatively low along the northwestern shoreline (Fig.~\ref{fig:nurdle}(b)). Both years showed this spatial contrast in winter and spring and high densities along the southern and western shorelines in fall, whereas summer densities along the northwestern shoreline were higher in 2025 than in 2026 (Supplementary Material Fig.~S14). The relative contributions of the 14 release sources varied across the five detection regions and seasons, with Toronto and Sandbanks Park contributing the largest shares of winter particle-events in US East and Canada East, respectively, in both years (Supplementary Material Fig.~S15). Because an individual particle can contribute multiple events at successive hours, elevated particle-event density reflects both particle transport into a region and sustained or repeated nearshore residence.

To assess the correspondence between simulated particle occupancy and observed shoreline plastic abundance, we compared the model results with Nurdle Patrol observations obtained through NOAA (Fig.~\ref{fig:nurdle}(c,d)). Surveys recorded relatively high nurdle abundances along the eastern shoreline (Fig.~\ref{fig:nurdle}(c)). Given the uneven distribution of surveys across months (Supplementary Material Fig.~S16), we compared regional rankings for spring 2025 and the full 2025 seasonal year (Fig.~\ref{fig:nurdle}(d)). Canada East had no qualifying surveys in either period, and US West met the minimum of three sampled sites only for the full seasonal year. Simulated nearshore occupancy per unit shoreline length was positively correlated with observed regional nurdle abundance, with Spearman's rank correlation coefficients of $\rho=0.87$ for spring 2025 ($n=3$) and $\rho=0.80$ for the full seasonal year ($n=4$). In both comparisons, US East exhibited the highest simulated occupancy and observed abundance among the eligible regions. These results suggest preliminary agreement in regional rankings, although the small number of eligible regions and the differences between simulated in-water plastic occupancy and observed shoreline nurdle abundance limit quantitative validation.

\section{Conclusion and Future Work}
This study investigates the spatial and temporal variability in the dispersal of microplastics and larger plastic debris in Lake Ontario by combining hydrodynamic analysis, Lagrangian particle tracking, and shoreline observations. Particle releases from cities and from parks and beaches are weighted by residential population and annual visitation, respectively. Distinct Stokes numbers were assigned to represent microplastics from urban sources and larger plastic debris, such as discarded water bottles, from recreational sources. Despite differences in particle inertia, microplastics and larger plastic debris exhibited similar transport pathways and spatial spreading when released from the same locations. Using two complete seasonal cycles from December 2024 to November 2026, we demonstrate that particle transport and spreading depend strongly on release location and seasonal circulation patterns, but are much less sensitive to differences in particle size and density within the parameter range examined.

Our particle tracking simulations reveal contrasting dispersal patterns between summer and winter. During winter, persistent eastward coastal currents facilitate long-distance transport along the southern shoreline and toward the eastern basin. During summer, more spatially heterogeneous circulation promotes offshore exchange and broader spreading across the western and central basins. Despite higher lake-averaged surface kinetic energy in summer, month-end MSD is generally greater in winter for many release sites, whereas the summed $1\sigma$ dispersion-ellipse area generally increases during summer. These findings demonstrate that particles can travel considerable distances while remaining relatively confined within a coastal current.

The continuous three-month simulations further reveal a pronounced seasonal dependence of particle accumulation. By the end of winter, particles were concentrated predominantly in the eastern basin, whereas by the end of fall, they accumulated primarily along the southern and eastern shorelines, from which they could continue moving northeastward toward the eastern basin as winter sets in. Spring and summer exhibited more extensive particle redistribution across the lake. During spring 2025, cumulative particle-event densities were particularly high along the southern and eastern shorelines. Comparison with Nurdle Patrol observations obtained through NOAA reveals positive Spearman rank correlations between simulated nearshore occupancy and observed regional nurdle abundance for both spring 2025 ($\rho=0.87$, $n=3$) and the full 2025 seasonal year ($\rho=0.80$, $n=4$). Although the limited number of eligible regions warrants caution, this agreement provides preliminary observational support for the modeled spatial patterns of particle accumulation.

Building upon this framework, future research will focus on identifying persistent transport pathways and accumulation zones to inform environmental monitoring and mitigation strategies. To better characterize the three-dimensional transport of plastic debris, future iterations of the model will incorporate fully three-dimensional Lagrangian particle tracking to resolve vertical mixing, sinking, resuspension, and transport across the thermocline. Accounting for the effects of direct windage, turbulence, biofouling, and aggregation \cite{HoffmanHittinger2017,vansebille2020physical} will enable a more comprehensive assessment of the environmental fate of plastic debris of different sizes and its potential ecological impacts. More extensive shoreline observations and field measurements of floating plastic debris will also be essential for evaluating model predictions and constraining source-specific plastic inputs. Ultimately, these improved predictions could help coastal managers identify where and when to deploy microplastic capture devices, including bio-inspired undulating-carpet mechanisms \cite{Pandey2023Carpet}, uncrewed surface vehicles employing interfacial pumping \cite{wagner2026usv}, and renewable fiber-capturing devices \cite{feng2026toward}.

\section*{Declarations}

\subsection*{Ethical Approval}
This study used numerical simulations and publicly available hydrodynamic, meteorological, and shoreline survey data and did not involve human or animal subjects. Therefore, ethical approval, consent to participate, and consent to publish are not applicable to this research.

\subsection*{Ethical Approval}
During the preparation of this manuscript, the authors used ChatGPT and Codex (OpenAI) to assist with manuscript drafting and revision, and the development of Python scripts for data analysis and visualization. The authors subsequently reviewed, verified, and revised the AI-assisted content and take full responsibility for the accuracy and integrity of the published work.

\subsection*{Funding}
This work was supported by funding from the National Oceanic and Atmospheric Administration (NOAA NA24OARX417C0598-T1-01).

\subsection*{Availability of data and materials}
The hydrodynamic nowcast data used in this study are publicly available from NOAA's Lake Ontario Operational Forecast System (LOOFS) through the Registry of Open Data on AWS (\url{https://registry.opendata.aws/noaa-ofs/}, S3 bucket: \texttt{noaa-nos-ofs-pds}). Meteorological data were obtained from the ERA5 reanalysis dataset through the Copernicus Climate Data Store, and shoreline nurdle observations were obtained from Nurdle Patrol records distributed through NOAA's Marine Microplastics Data Portal. The custom Python scripts used for hydrodynamic analysis, FTLE computation, and particle tracking, along with the specific processed datasets that support the findings of this study, are openly available in the OSF repository at \url{https://doi.org/10.17605/OSF.IO/58FSU}.

\begin{acknowledgments}
The authors thank the National Oceanic and Atmospheric Administration (NOAA) for providing hydrodynamic data through the Lake Ontario Operational Forecast System (LOOFS), the Copernicus Climate Change Service (C3S) for providing ERA5 reanalysis data, and the Nurdle Patrol volunteers for contributing shoreline plastic pellet observations.
\end{acknowledgments}

\bibliography{apssamp}

\end{document}